\documentclass[a4paper,nofootinbib]{revtex4}

\usepackage{xcolor}
\usepackage{soul} 
\usepackage{comment}
\usepackage{cancel}
\usepackage[totalwidth=460truept,totalheight=622truept]{geometry}
\usepackage{latexsym,graphicx,amsfonts,amssymb,amsmath,xcolor,dsfont,float}
\usepackage{amsmath}
\usepackage[hypertexnames=false,hidelinks]{hyperref}

\def\theequation{\arabic{section}.\arabic{equation}}
\newcommand{\sect}[1]{\setcounter{equation}{0}\section{#1}}
\renewcommand{\theequation}{\thesection.\arabic{equation}}
\global\arraycolsep=1truept
\renewcommand{\theequation}{\arabic{section}.\arabic{equation}}
\usepackage[british]{babel}
\usepackage{xcolor}
\usepackage{booktabs}
\usepackage{latexsym}
\usepackage{amssymb}
\usepackage{amsmath}
\usepackage{graphicx}
\usepackage{tabularx}
\usepackage{cancel}
\usepackage{hyperref}

\hypersetup{
    colorlinks=true,
    linkcolor=black,
    citecolor=blue,
    filecolor=black,
    urlcolor=blue
}
\usepackage[capitalise]{cleveref}
\usepackage[utf8]{inputenc}
\usepackage[normalem]{ulem}
\usepackage{comment}
\usepackage{cancel}
\usepackage[totalwidth=460truept,totalheight=622truept]{geometry}
\usepackage{latexsym,graphicx,amsfonts,amssymb,amsmath,xcolor,dsfont,float}
\usepackage[hypertexnames=false,hidelinks]{hyperref}

\def\theequation{\arabic{section}.\arabic{equation}}

\renewcommand{\theequation}{\thesection.\arabic{equation}}
\global\arraycolsep=1truept
\renewcommand{\theequation}{\arabic{section}.\arabic{equation}}

\newcommand{\be}{\begin{equation}}
\newcommand{\ee}{\end{equation}}
\newcommand{\dd}{\mathrm{d}}

\usepackage[format=hang,font=small,textfont=it]{caption}

\begin{document}

\title{

Quasi-Normal Modes of Regular Black Holes  with a de Sitter Core:\\ Axial Perturbations and Extremal Limit}

\author{Mariano Cadoni$^{a,b}$}
\email{mariano.cadoni@ca.infn.it}

\author{Lorenzo Orlando$^{a,b}$}
\email{lorenzo.orlando@ca.infn.it}

\author{Marco Piva$^{b}$}
\email{marco.piva@ca.infn.it}

\affiliation{$^{a}$Dipartimento di Fisica, Universit\`a di Cagliari, Cittadella Universitaria, 09042 Monserrato, Italy}
\affiliation{$^{b}$I.N.F.N, Sezione di Cagliari, Cittadella Universitaria, 09042 Monserrato, Italy}

\begin{abstract}
We study the Quasi-Normal Mode (QNM) spectrum of axial gravitational perturbations for regular black holes (BHs) with a de Sitter core, sourced by an anisotropic fluid, using the WKB approximation. The considered class, parametrized by a positive constant $a$, includes the Fan–Wang, Bardeen and Hayward BHs. We adopt two prescriptions for closing the fluid perturbation equations and express the QNM frequencies in terms of the dimensionless quantity $R_s\omega$, which depends only on $a$ and on the ratio $\alpha$ between the additional BH hair and the Schwarzschild radius $R_s$. All computed modes have negative imaginary parts, consistent with linear stability. As $\alpha$ increases, the real part of the frequencies grows, while the damping rate exhibits a qualitatively different behavior depending on $a$. Above a threshold $a_t$, approaching a universal value in the large-$l$ limit, it decreases monotonically; below $a_t$, it first increases and then decreases. Consequently, the largest deviations from Schwarzschild damping rates occur either at extremality or at an intermediate value of $\alpha$. We also investigate the near-extremal regime, finding that the QNM frequencies differ from their extremal values by quadratic corrections in the Hawking temperature. These results may help distinguish different regular BH models at the phenomenological level.
\end{abstract}

\maketitle

\sect{Introduction}
Regular black holes (BHs), namely solutions of the gravitational field equations in which spacetime singularities are absent, have attracted interest for a long time~\cite{bardeen,Dymnikova:1992ux,Ayon-Beato:1998hmi,Hayward:2005gi,Ayon-Beato:2000mjt,Bronnikov:2000vy, Nicolini:2005vd, Carballo-Rubio:2025fnc,Cadoni:2023lqe,Cadoni:2023lum,Cadoni:2024rri,Cadoni:2026ejk,Fan:2016hvf,Carballo-Rubio:2018pmi,Carballo-Rubio:2022kad,Lan:2023cvz,Bambi:2023try,Bambi:2016wmo,Burzilla:2020bkx,Giacchini:2021pmr,Mo:2022szw,Zhou:2022yio,Zhou:2023lwc,dePaulaNetto:2023cjw,Burzilla:2023xdd,dePaulaNetto:2021axj,Bueno:2024dgm,Bueno:2025zaj,Fernandes:2025eoc,Fernandes:2025mic,Eichhorn:2025pgy,Bueno:2026dln,Borissova:2026wmn}. Initially the motivations were mainly theoretical. Indeed, the resolution of the singularities of general relativity (GR) through quantum gravity (QG) effects~\cite{Bonanno:2000ep, Mathur:2005zp, Modesto:2005zm, Ashtekar:2023cod} and the relationship with the well-known singularity theorems of GR~\cite{Penrose:1964wq, Hawking:1967ju, Hawking:1970zqf,Hawking:1973uf, Senovilla:1998oua} made these objects natural subjects of study. More recently, after the first detection of gravitational waves (GWs) from BH mergers~\cite{LIGOScientific:2016aoc}, regular BHs have received renewed attention, since they could in principle be distinguished from their singular counterparts by third-generation GW interferometers like the Einstein Telescope (ET)~\cite{ET:2025xjr}. 

Among the regular BH metrics, a prominent role is played by static solutions with a de Sitter (dS) core sourced by an anisotropic fluid ~\cite{Dymnikova:2003vt, Cadoni:2022chn}. They represent the simplest deformation of the Schwarzschild solution, whose central singularity is regularized by the dS behavior near $r=0$. The dS core introduces an additional BH hair $\ell$ with the dimensions of a length, related to its curvature radius~\cite{Cadoni:2022chn}. The presence of two hairs, the mass $M$ (or equivalently the Schwarzschild radius $R_s$) and $\ell$, gives rise to a causal structure similar to that of the charged Reissner--Nordstr\"om (RN) BH in GR~\cite{Dymnikova:2002sv, Hayward:2005gi}. For $\ell\ll R_s$ the spacetime has an inner and an outer event horizon. As $\ell$ increases the two horizons may merge, forming an extremal BH with a single horizon, and for even larger values of $\ell$ one obtains a star-like, horizonless object~\cite{Dymnikova:2001fb, Carballo-Rubio:2022nuj}. At extremality and in the near-horizon approximation, the BH geometry factorizes as a two-dimensional anti-de Sitter spacetime times a two-sphere~\cite{Cadoni:2022chn}. These geometric properties have a strict correspondence with the thermodynamical behavior of the BH, which is again similar to that of the RN BH. Indeed, the extremal BH is a zero-temperature state with non-vanishing entropy, and there is a phase transition between small and large BHs~\cite{Hawking:1982dh, Pavon:1991kh, Witten:1998zw, Chamblin:1999hg, Wu:2000id, Cadoni:2009xm, Kubiznak:2012wp, Rajagopal:2014ewa, Mandal:2016anc, Li:2020nsy, Cadoni:2022chn}.

BHs with a dS core are also well motivated from the point of view of QG, since they appear in several approaches to the UV completion of GR, such as nonlocal gravity~\cite{Koshelev:2024wfk,Buoninfante:2018xiw,Edholm:2016hbt,Koshelev:2018hpt,Burzilla:2020utr,Giacchini:2016xns,Boos:2018bxf,Boos:2020qgg,Boos:2021suz,Cadoni:2026cfi}, the functional renormalization group~\cite{Eichhorn:2022bgu, Platania:2023srt, Bonanno:2024wvb} and non-commutative geometry~\cite{Nicolini:2005vd, Nicolini:2009gw, Modesto:2010uh}.  Furthermore, recent investigations \cite{Cadoni:2024jxy, Cadoni:2024rri} of the coupling between BHs and the cosmological dynamics indicate that the mass of regular BHs should be linear in the scale factor of the universe, while that of the Schwarzschild BH remains unaffected by cosmic expansion. A complete classification and characterization of BHs with a dS core sourced by an anisotropic fluid has been performed in Ref.~\cite{Cadoni:2022chn}, with particular emphasis on the possibility that the hair $\ell$ be super-Planckian, for instance because it could be generated by long-range QG effects~\cite{Tuveri:2019zor,Cadoni:2020mgb}. This possibility is also appealing from the phenomenological point of view, since it would make these BHs observable in the near future through tests of the nature of BHs. These include BH imaging by the Event Horizon Telescope~\cite{EventHorizonTelescope:2019dse}, the orbits of stars around supermassive BHs~\cite{Cadoni:2022vsn} and the GW signal emitted in the ringdown phase of binary BH mergers, detected by third-generation interferometers like ET \cite{ET:2025xjr}.

From the theoretical point of view, the first step to test the existence of BHs with a dS core through the GW channel is the computation of the Quasi-Normal Mode (QNM) spectrum, which describes the linear response of the solution to different kinds of perturbations. The QNM frequencies have been computed for some relevant members of the class~\cite{Fernando:2012yw, Lin:2013ofa, Toshmatov:2015wga,Wu:2018xza,Rincon:2020cos,Lopez:2022uie,Flachi:2012nv,Konoplya:2023ahd,Konoplya:2022hll,Konoplya:2023ppx,Bhattacharyya:2026itm,Lutfuoglu:2026rqe,Bolokhov:2025egl,Batic:2026urs} for scalar and metric perturbations, using the WKB approximation~\cite{Schutz:1985km,Iyer:1986np,Iyer:1986nq,Konoplya:2003dd,Konoplya:2004ip} or the Leaver method~\cite{Leaver:1985ax, Leaver:1990zz, Nollert:1993zz}. However, for the full class of BHs with a dS core described by equation~\eqref{metricgeneral} below, the QNM spectrum has been derived only in the eikonal (large-$l$) limit~\cite{Cadoni:2022chn} or for large $n$~\cite{DellaRocca:2026vmu}, and only for scalar perturbations. This is unsatisfactory, because on general grounds the spectrum is expected to depend on the particular solution under consideration. This is also evident from the different subleading asymptotic behavior at large $r$. For example, the Hayward~\cite{Hayward:2005gi} and the Fan--Wang~\cite{Fan:2016hvf} BHs have the same leading Schwarzschild behavior, but their subleading terms scale as $1/r^4$ and $1/r^2$, respectively, with a strong impact on the orbits of stars around the BH~\cite{Cadoni:2022vsn}.

In this paper we fill some of these gaps for a broad subclass of BHs with a dS core, characterized by the metric function
\be
\label{metricgeneral}
F(r)=1-\frac{2GMr^2}{\left(r^a+\ell^a\right)^{\frac{3}{a}}},\qquad a>0.
\ee
This family contains the Fan--Wang ($a=1$)~\cite{Fan:2016hvf}, Bardeen ($a=2$)~\cite{bardeen} and Hayward ($a=3$)~\cite{Hayward:2005gi} BHs as particular cases, and is of interest for its symmetries~\cite{Cadoni:2023nrm}.  We study gravitational axial perturbations, which require a prescription for the perturbations of the anisotropic fluid. We consider two different closures of the system (irrotational and semi-static) and compute the QNM frequencies in the WKB approximation up to third order. By dimensional analysis, the product $\tilde{\omega}\equiv R_s\omega$ depends only on $a$ and on the dimensionless hair $\alpha=\ell/R_s$, which directly measures the deviation from the Schwarzschild frequencies. This allows us to follow the real and imaginary parts of $\tilde{\omega}$ from the Schwarzschild limit up to extremality, for the whole family and not only for particular members. We find that the real part of $\tilde{\omega}$ grows monotonically with $\alpha$ for every $a$, while the damping rate has a qualitatively different behavior depending on whether $a$ is above or below a threshold value $a_t$, which we determine in the large-$l$ limit. Finally, we study the near-extremal expansion of the frequencies and relate it to the Hawking temperature.

The structure of the paper is as follows. In~\cref{sect:backgeometry} we review the main features of the BH geometries defined by~\eqref{metricgeneral} and of their matter sources, and we briefly discuss the energy conditions and the thermodynamics. In~\cref{sect:axialP} we introduce the formalism for axial perturbations, which involve both the metric and the anisotropic fluid. In~\cref{sect:QNM} we derive the QNM spectrum and discuss its behavior as a function of $\alpha$, $a$ and in the near-extremal expansion. \cref{sect:conclusions} contains our conclusions. Finally, in Appendix~\ref{app:A} we give further details about perturbation theory with anisotropic fluids, whereas in Appendix~\ref{app:B} we give some numerical values for the QNM frequencies.

\sect{Background geometry and matter}
\label{sect:backgeometry}
We consider a four-dimensional static and spherically symmetric background geometry
\be
\label{metric}
ds^2=g_{\mu\nu}\dd x^{\mu}\dd x^{\nu}=-F(r)\dd t^2+\frac{1}{F(r)}\dd r^2+r^2\dd \theta^2+r^2\sin^2\theta\dd\phi^2
\ee
sourced by an energy-momentum tensor that describes an anisotropic fluid \cite{Bowers:1974tgi, Letelier:1980mxb}
\be
T_{\mu\nu}=(\rho+p_t)u_{\mu}u_{\nu}+p_tg_{\mu\nu}-(p_t-p_r)w_{\mu}w_{\nu},
\ee
where $p_r,p_t$ are the radial and tangential components of the pressure, respectively, and
\be
u_{\mu}u^{\mu}=-1, \qquad w_{\mu}w^{\mu}=1, \qquad w_{\mu}u^{\mu}=0.
\ee
In the reference frame that is comoving with the fluid we have
\be
u_{\mu}=\left(\sqrt{F},0,0,0\right), \qquad w_{\mu}=\left(0,1/\sqrt{F},0,0\right).
\ee 

The Einstein equations
\be
R_{\mu\nu}-\frac{1}{2}g_{\mu\nu}R=\kappa^2T_{\mu\nu}, \qquad \kappa^2=8\pi G
\ee
give three independent equations
\be\label{eq:backgroundeq}
\rho+p_r=0, \qquad rF'+F-1=\kappa^2r^2p_r, \qquad rF''+2F'=2r\kappa^2p_t,
\ee
which allow us to write the energy density $\rho$ and the pressures $p_r$ and $p_t$ in terms of $F$.
In the rest of the paper we consider the metric function~\eqref{metricgeneral}.

Since we are mainly interested in the deviation of these BH solutions from the Schwarzschild one, it is useful to parametrize the metric and all other quantities in terms of dimensionless variables using the Schwarzschild radius $R_s=2GM$ and
\be
\alpha=\frac{\ell}{R_s},\qquad y=\frac{r}{R_s}. 
\ee
In this way the metric function depends explicitly only on the additional hair $\alpha$ and $a$. For the metric function $F(r)$ we have 
\be
\mathcal{F}(y)\equiv F(y R_s)=1-\frac{y^2}{\left(y^a+\alpha^a\right)^{\frac{3}{a}}}.
\ee

As mentioned above, these metrics have a dS core. Indeed, for small $y$ we have
\be
\mathcal{F}(y)=1-\frac{y^2}{\alpha^3}+\frac{3}{a\alpha}\left(\frac{y}{\alpha}\right)^{2+a}+\mathcal{O}(y^{2+2a}),
\ee
with an effective cosmological constant $\Lambda=\frac{3}{\alpha^3 R_s^2}$, while for large $y$ we recover the Schwarzschild asymptotic behavior
\be
\mathcal{F}(y)=1-\frac{1}{y}+\frac{3\alpha^a}{ay^{1+a}}+\mathcal{O}(y^{-1-2a}).
\ee
For $\alpha=0$ we get the Schwarzschild solution, whereas a series expansion near $\alpha=0$ gives the deviations.

Studying $\mathcal{F}$ it is easy to see that there are in general two horizons. The $y$ coordinate of the external one is given by
\be\label{eq:yh}
y_h=\left\{\frac{1}{3}\left[1-3\alpha^a+2\sqrt{1-6\alpha^a}\,\cos\left(\frac{\Theta}{3}\right)\right]\right\}^{1/a},
\ee
\be
\Theta\equiv\arccos\!\left[\frac{2-18\alpha^a+27\alpha^{2a}}{2\left(1-6\alpha^a\right)^{3/2}}\right]\in[0,\pi].
\ee
Moreover, we can find the value of $\alpha$ for a single-horizon BH, i.e. the extremal case. This is obtained by imposing that the real and positive solutions of $\mathcal{F}=0$ 
are degenerate, which means that also $\mathcal{F}'=0$ on those points. The solution is
\be
\label{eq:alphae}
\alpha_e=\left(\frac{4}{27}\right)^{\frac{1}{a}}, \qquad y_{he}=\left(\frac{8}{27}\right)^{\frac{1}{a}},
\ee
where $y_{he}$ is the position of the horizon.

As it is typical for standard charged and/or rotating BHs, the extremal, near-horizon geometry of these spacetimes takes the form $\mathrm{AdS}_2 \times S^2$, where both the $\mathrm{AdS}_2$ length scale $L_2$ and the $S^2$ radius are of order $R_s$.
In this regime at leading order the metric reads~\cite{Cadoni:2022chn}
\be
\dd s^2 = -\frac{(r-r_e)^2}{L_2^2}\,\dd t^2
+ \frac{L_2^2}{(r-r_{e})^2}\,\dd r^2
+ r_e^2\,\dd\Omega^2,
\ee
with $r_{e}=R_sy_{he}$ and $L_2^2=\frac{3}{a}\left(\frac{2}{3}\right)^{\frac{6}{a}}R_s^2$.

Since for $\alpha>\alpha_e$ there is no horizon, we restrict to $\alpha\in\left[0,\alpha_e\right]$, so that $\ell<R_s$ in all cases. For astrophysical BHs with a Planckian hair $\ell$, the parameter $\alpha$ is small and far from extremality, i.e. $\alpha\ll\alpha_e<1$. Therefore, the deviations from the Schwarzschild solution are tiny and out of reach even for the next generation of GW detectors. However, it has been proposed that $\ell$ might be super-Planckian~\cite{Cadoni:2022chn}. In this case $\ell$ can still be smaller than $R_s$, but $\alpha$ may be a sizable fraction of $\alpha_e$. Then the deviations become observable, and regular BHs may even approach extremality. An upper bound on $\ell$ has been obtained for the Fan--Wang BH ($a=1$) from the data on the orbits of the S2 star around Sgr~A$^*$~\cite{Cadoni:2022vsn}.

\subsection{Energy conditions}

With the choice~\eqref{metricgeneral} for the metric function $F$, the energy density and pressures read
\be
\hat{\rho}\equiv R_s^2\kappa^2\rho=\frac{3\alpha^a}{\left(y^a+\alpha^a\right)^{\frac{3+a}{a}}}, \qquad \hat{p}_t=R_s^2\kappa^2p_t=\frac{3\alpha^a\left[(1+a)y^a-2\alpha^a\right]}{2\left(y^a+\alpha^a\right)^{\frac{3+2a}{a}}}, \qquad \hat{p}_r=-\hat{\rho},
\ee
where the hatted quantities are dimensionless.
The null energy condition (NEC) gives
\be
\hat{\rho}+\hat{p}_t\geq 0, \qquad \hat{\rho}+\hat{p}_r\geq 0.
\ee
The latter condition is saturated, and the former is always satisfied since
\be
\hat{\rho}+\hat{p}_t=\frac{3(3+a)(y\alpha)^a}{2\left(y^a+\alpha^a\right)^{\frac{3+2a}{a}}}\geq 0, \qquad \forall a> 0.
\ee
Alternatively, we can note that $\hat\rho'(y)<0$~\cite{Cadoni:2022chn}.
Since the NEC holds, the weak energy condition (WEC) reduces to
\be
\hat{\rho}\geq 0,
\ee
which is satisfied. However, the strong energy condition (SEC) might be violated. In fact, it implies
\be
\hat{\rho}+\hat{p}_r+2\hat{p}_t=2\hat{p}_t\geq 0,
\ee
which reduces to
\be
y\geq \left(\frac{2}{1+a}\right)^{\frac{1}{a}}\alpha.
\ee
Outside the external horizon we have
\be
\label{eq:yex}
y\geq y_h\geq y_{he}.
\ee
Therefore, to show that the SEC is always satisfied outside the external horizon it is sufficient to check that
\be
\label{eq:yex1}
y_{he}\geq\left(\frac{2}{1+a}\right)^{\frac{1}{a}}\alpha, \qquad \forall \alpha\in\left[0,\alpha_e\right].
\ee
The right-hand side gets its largest value at $\alpha=\alpha_e$, where the inequality becomes
\be
(1+a)^{\frac{1}{a}}>1, \qquad \forall a>0,
\ee
which is true.
In the interior, instead, the SEC can be violated, which is expected due to the dS core.
The SEC can also be violated in the case of horizonless objects, i.e. for $\alpha>\alpha_e$.

Finally, the dominant energy condition (DEC) implies
\begin{equation}
  \hat\rho \ge 0, \qquad \hat\rho \ge |\hat p_r|, \qquad \hat\rho \ge |\hat p_t| .
  \label{eq:DEC}
\end{equation}
The first two conditions are trivially satisfied, while the third one implies\footnote{One of the two conditions coming from the absolute value gives $y\geq 0$.}
\begin{equation}
  \left|\frac{1+a}{2}\,y^a-\alpha^a\right| \le y^a+\alpha^a
  \quad\Longleftrightarrow\quad
  (a-1) y^a \le 4\alpha^a.
  \label{eq:DECt}
\end{equation}
For $a\le1$ the inequality is satisfied, while for $a>1$ the DEC is
violated for $y>\left(\frac{4}{a-1}\right)^{1/a}\alpha$. Since $y$ is unbounded
from above, there is always a violation outside the external horizon. Whether
the whole exterior region violates the DEC depends on $a$ and on $\alpha$, and
can be determined by comparing the threshold with $y_h$. Since the threshold
grows with $\alpha$ and $y_h\ge y_{he}$ for every $\alpha\le\alpha_e$, the whole
region outside the horizon violates the DEC if
\begin{equation}
  \left(\frac{4}{a-1}\right)^{\frac1a}\alpha_e \le y_{he}
\quad\Longleftrightarrow\quad a\ge 3 .
  \label{eq:DECcond}
\end{equation}
For $a=3$ and $\alpha=\alpha_e$ the threshold coincides with the
horizon, where the DEC is saturated, and it is violated for $y>y_h$. For $a=3$ and
$\alpha<\alpha_e$ the threshold lies inside the horizon, so the DEC is violated
at the horizon and everywhere outside. The same holds for $a>3$. For $1<a<3$ the DEC can be violated in the whole exterior region or just for large enough $y$ depending on $\alpha$. 
The violation occurs in the whole exterior region when $y_h>\alpha\left(\dfrac{4}{a-1}\right)^{\frac{1}{a}}$. Using that $\mathcal{F}(y_h)=0$ and after some straightforward computations we find that the previous inequality holds for
\begin{equation}
    0\le\alpha\le\alpha^*,\quad \alpha^*=\left[\dfrac{16(a-1)}{(a+3)^3}\right]^{\frac{1}{a}}\le\alpha_e.
\end{equation}
The DEC can instead hold in a neighborhood of the horizon when $\alpha^*\le\alpha\le \alpha_e$, being violated only at larger $y$.

To summarize, the NEC and WEC are always satisfied, the SEC is violated only in the interior or for horizonless objects, while the DEC is satisfied everywhere for $0< a\le 1$, and it is violated for $a>1$ at large $y$. It is interesting to notice that a minimal violation of energy conditions is realized for $0< a\le 1$, which contains the Fan--Wang BH as particular case. Minimal violation means that all the energy conditions are satisfied but the SEC, which is only violated in the BH interior. This is a physically reasonable scenario, because it is expected that quantum effects violate the SEC in the BH interior to resolve the central BH singularity.    Conversely, for $a>1$, which contains the Hayward and the Bardeen BHs as particular cases, violations of the energy conditions are not minimal: apart from the violation of SEC in the BH interior, we also have a quite problematic violation of DEC at large $y$.

\subsection{Thermodynamics}

The thermodynamical properties of a broad class of BH models, including~\eqref{metricgeneral}, have been extensively discussed in~\cite{Cadoni:2022chn}. In the following we specialize to the case studied here and highlight the main features. It is convenient to use again $R_s$ and $\alpha$. In this way the various thermodynamical quantities can be written as those in the Schwarzschild case times a dimensionless function of $\alpha$. However, we should keep in mind that from the thermodynamical point of view the families of BHs should be studied at fixed $\ell$, not at fixed $\alpha$. We take this into account in the derivation of the specific heat below.

Adopting the usual definitions for the Hawking temperature $T_H$, the BH mass $M$ and the area-law entropy $S_A$ we find
\begin{equation}\label{eq:TMS}
    T_H(R_s,\alpha) 
    =\dfrac{1}{4\pi R_s}\dfrac{y_h^a-2\alpha^a}{y_h(y_h^a+\alpha^a)}, \qquad
    M(R_s)=\dfrac{R_s}{2G},\qquad S_A(R_s,\alpha)= \frac{\pi R_s^2}{G}y_h^2,
\end{equation}
where we recall that $y_h$ is a function of $\alpha$ (and $a$) given by~\eqref{eq:yh}. In agreement with the literature on these models, the temperature is non-monotonic with respect to the horizon radius $r_h=y_h R_s$, exhibiting one maximum for any $a$. This behavior signals a phase transition, as it can be seen by computing the specific heat. As mentioned above, we do that while keeping $\ell$ fixed. Therefore, the specific heat is given by
\be
    C_{\ell}=\left(\frac{\dd M}{\dd T_H}\right)_{\ell}=-\dfrac{2\pi R_s^2}{G}\left[\dfrac{y_h(y_h^a-2\alpha^a)(y_h^a+\alpha^a)}{y_h^{2a}-(1+3a)\alpha^a y_h^a-2\alpha^{2a}}\right],
\ee
which diverges at
\begin{equation}
    y_{h,\rm{max}}=\alpha\left[\frac{(1 + 3 a)}{2} + \sqrt{2  + \frac{(1 + 3 a)^2}{4} }\right]^\frac{1}{a}
\end{equation}
and is zero at extremality.

For BHs with $r_h < r_{h,\rm{max}}=y_{h,\rm{max}}R_s$, which corresponds to $\alpha$ near $\alpha_e$, the specific heat is positive, while it becomes negative for $r_h>r_{h,\rm{max}}$, i.e. for $\alpha\ll \alpha_e$. Thus, near-extremal BHs are thermodynamically favored with respect to those with smaller values of $\alpha$~\cite{Cadoni:2022chn}. 
Moreover, in agreement with~\cite{Cadoni:2022chn}, near the extremality we have the simple behavior of the BH mass
\be
\label{scalingm}
M-M_e=\frac{2\pi^23^{\frac{3+a}{a}}\ell^3}{aG}T_H^2+\mathcal{O}(T_H^3), \qquad M_e=\frac{3^{\frac{3}{a}}\ell}{2^{\frac{2+a}{a}}G}.
\ee
The quadratic scaling in $T_H$ is the thermodynamical signature of the presence of the $\mathrm{AdS}_2\times S^2$ throat in  the extremal, near-horizon geometry. It signals the presence of a gap in the mass spectrum above extremality at semiclassical level~\cite{Maldacena:1998uz}.

Finally, we should mention that we used the area-law formula to derive the entropy in~\eqref{eq:TMS}, which, for the BH class studied here, violates the first principle of thermodynamics at fixed $\ell$, i.e.
\be\label{eq:firstprinciple}
\left(\dd M-T_H\dd S_A\right)_{\ell}\neq 0.
\ee
Alternatively, we can define an entropy directly from the first principle by requiring $\left(\dd M-T_H\dd S\right)_{\ell}=0$ and integrating. The result reads
\be\label{eq:entropy}
S(R_s,\alpha)=\frac{\pi R_s^2y_h^2}{G}\, {}_2F_1\left(-\frac{3}{a},-\frac{2}{a};1-\frac{2}{a};-z^a\right), \quad   \forall a\neq \frac{2}{k}, \quad k\in\mathbb{N}^+,
\ee
where ${}_2F_1(A,B;C;x)$ is the hypergeometric function, $z\equiv \alpha/y_h$ and the integration constant is fixed by requiring that the area law be recovered in the limit
$\alpha\to 0$~\cite{Cadoni:2022chn}.
 
If $a=2/k$ the entropy should be computed case by case. For example, for $a=1$ and $a=2$ we have

\begin{align}
S_{a=1}&=\frac{\pi R_s^2 y_h^2}{G}\left[1+6z\left(1-z\ln z-\frac{z^2}{3}\right)\right],\\[2ex]
S_{a=2}&=\frac{\pi R_s^2y_h^2}{G}\left[(1-2z^2)\sqrt{1+z^2}+3z^2\,\mathrm{arccsch}\,z \right].
\end{align}

Instead, for $a=3$ the hypergeometric function in~\eqref{eq:entropy} reduces to a polynomial and we get
\be
S_{a=3}=\frac{\pi R_s^2y_h^2}{G}\left(1-2z^3\right).
\ee
Interestingly, with this definition of entropy, the extremal Hayward ($a=3$) BH has zero entropy.

\sect{Axial perturbations}
\label{sect:axialP} 
In this section we work out the equations for axial perturbations of the metric~\eqref{metric} without using the explicit form of $F(r)$, to keep the derivation generic. Because of spherical symmetry, in the decomposition into spherical harmonics we can set the order $m$ to zero. Every perturbation is implicitly dependent on the degree $l$.

The gravitational and fluid perturbations are defined as
\be\label{eq:deltag}
g_{\mu\nu}=\bar{g}_{\mu\nu}+\delta g_{\mu\nu},
\ee
\be\label{eq:deltavel}
u^{\mu}=\bar{u}^{\mu}+\delta u^{\mu}, \qquad w^{\mu}=\bar{w}^{\mu}+\delta w^{\mu},
\ee
respectively, where the barred functions are the background quantities defined in the previous section. The scalar quantities $\rho$, $p_r$ and $p_t$ do not contain axial perturbations.
The functions in~\eqref{eq:deltag} and~\eqref{eq:deltavel} can be parametrized by means of five independent functions $h_0, h_1, h_2, U, W$. After choosing the gauge condition $h_2=0$, the remaining perturbations in terms of spherical harmonics read as follows
\be
\delta g_{\mu\nu}=\left(\setlength\arraycolsep{4pt}\begin{array}{cccc}
0&0&0& h_0(r,t)\sin\theta \;\partial_{\theta}Y_{l0}(\theta)\\
0&0&0& h_1(r,t)\sin\theta \;\partial_{\theta}Y_{l0}(\theta)\\
0&0&0&0\\
h_0(r,t)\sin\theta \;\partial_{\theta}Y_{l0}(\theta)& h_1(r,t)\sin\theta \;\partial_{\theta}Y_{l0}(\theta)& 0&0
\end{array}\right),
\ee
\be \label{vel}
\delta u^{\mu}=\left(0,0,0,-\frac{\sqrt{F}U(r,t)}{r^2\sin\theta} \;\partial_{\theta}Y_{l0}(\theta)\right), \qquad \delta w^{\mu}=\left(0,0,0,-\frac{W(r,t)}{\sqrt{F}r^2\sin\theta}\partial_{\theta}Y_{l0}(\theta)\right),
\ee
\be
\delta u_{\mu}=\left(0,0,0,-\frac{FU+ h_0}{\sqrt{F}} \sin\theta \; \partial_{\theta}Y_{l0}(\theta)\right), \qquad \delta w_{\mu}=\left(0,0,0,-\frac{W- F h_1}{\sqrt{F}} \sin\theta \; \partial_{\theta}Y_{l0}(\theta)\right).
\ee

From the perturbed Einstein equations
\be
\delta G_{\mu\nu}=\kappa^2\delta T_{\mu\nu}
\ee
we get three independent equations. We perform the Fourier transform in the time variable
\be
h_0(r,t)=\int_{-\infty}^{\infty}\frac{\dd\omega}{2\pi}\tilde{h}_0(r,\omega)e^{-i\omega t}
\ee
and analogous expressions for the other perturbations. From now on we omit the tilde and the $\omega$ dependence. Then the equations read

\be\label{eq:eqa1}
-\frac{2r^2  W \kappa^2\sigma}{F}+\frac{2 i r \omega  h_0}{F}+\left[2-l-l^2+\frac{r^2 \omega ^2}{F}+2
   r^2 \kappa ^2\sigma\right] h_1-\frac{i r^2 \omega  h_0'}{F}=0,
\ee
\be\label{eq:eqa2}
r^2 F \left(h_0''+i \omega  h_1'+2\kappa^2\sigma  U \right)+2 i r \omega  F h_1+\left[2-l-l^2-2 F+2 r^2\kappa^2\sigma\right] h_0=0,
\ee
\be\label{eq:eqa3}
\frac{i r \omega  h_0}{F}+\left(1-F+r^2 \kappa ^2 p_r\right) h_1+r F h_1'=0,
\ee
where
\be
\sigma\equiv p_r-p_t.
\ee
From~\eqref{eq:eqa3} we obtain $h_0$ and insert it back into the other two equations. Then we perform the redefinition
\be \label{h1Q}
h_1=\frac{r Q}{F}
\ee
and equation~\eqref{eq:eqa1} becomes
\be\label{eq:eqQ}
Q''+\frac{F' Q'}{F}+\left(\frac{\omega ^2}{F^2}-\frac{3}{r^2}+\frac{3-l^2-l+r^2 \kappa ^2 p_r+2 r^2 \kappa ^2
   \sigma}{r^2 F}\right) Q-\frac{2\kappa^2 \sigma W}{r F}=0.
\ee
Finally, instead of using~\eqref{eq:eqa2} we use the nonvanishing component of
\be\label{eq:eqTA}
\delta(\nabla^{\mu}T_{\mu\nu})=0,
\ee
which gives\,\footnote{For our solutions $\sigma=-(\rho+p_t)$ is nonvanishing for $\alpha>0$ (see the NEC discussion in \cref{sect:backgeometry}), so the divisions by $\sigma$ are well defined.}
\be \label{cov_conserv}
W'-W \frac{p_t'}{\sigma }-i \omega  U+\frac{r p_t'}{\sigma }Q=0.
\ee

In order to close the system we need to give additional conditions that fix or relate the perturbations $U$ and $W$ with the gravitational ones.
There is some degree of arbitrariness in doing this. Two main routes have been followed until now~\cite{Damour:2009vw,Landry:2015cva,Pani:2018inf,Chakraborty:2024gcr,DOnofrio:2026ulh,Zhao:2026eti,Mondal:2026hki,Rodriguez-Ruiz:2026xye}. The first one, which we follow in the main body of this paper, is to impose some constraints directly at the level of $U$ or $W$. The second one, which we describe in Appendix~\ref{app:A}, consists in relating the perturbations $U$ and $W$ through a displacement vector.

In the following we give various choices that reduce the number of independent equations to only one, which in the tortoise coordinate
\be
\dd r_*=\frac{\dd r}{F(r)},
\ee
is of the Schr\"odinger type, i.e.
\be\label{eq:schrotype}
\frac{\dd^2Q}{\dd r_*^2}+(\omega^2-V)Q=0,
\ee
where $V$ is a potential that depends on the additional condition chosen on the fluid.

We do not study the polar perturbations since they give a system of coupled equations that are much more complicated, and simplifying them would require imposing further conditions on the anisotropic fluid. 

\subsection{Irrotational case}
Following~\cite{Pani:2018inf,DOnofrio:2026ulh,Zhao:2026eti}, one option is to relate the velocity perturbations with the metric perturbations by imposing zero vorticity for $u^{\mu}$, i.e.
\be\label{eq:vort}
\frac{1}{2}\epsilon^{\lambda\beta\mu\nu}u_{\nu}\nabla_{\mu}u_{\beta}=0.
\ee
Equation~\eqref{eq:vort} is solved by
\be
U=-\frac{h_0}{F}=\frac{Q+rQ'}{i\omega},
\ee
where the first equality follows from the vorticity condition, which sets $\delta u_\phi=0$, and the second one from~\eqref{eq:eqa3} and~\eqref{h1Q}.
Plugging this back into equation~\eqref{cov_conserv} we have
\be
W'-W\frac{p_t'}{\sigma}-Q-rQ'+\frac{rp'_t}{\sigma}Q=0.
\ee
A general solution can be written as
\be
W=r Q+G(r),
\ee
where $G$ is a function such that
\be\label{eq:eqG}
\sigma G'=p_t'G.
\ee
Equation~\eqref{eq:eqG} is linear and homogeneous in $G$, so its general solution is a fixed function of the background multiplied by an arbitrary constant amplitude, which does not depend on $Q$. When $W=rQ+G$ is inserted in~\eqref{eq:eqQ}, this contribution does not modify the potential. It appears instead as a source term in the equation for $Q$, completely determined by the background and independent of $Q$ itself. The QNM frequencies are determined by the homogeneous equation, since a source can only affect the excitation amplitudes of the modes and not their frequencies. Therefore, without loss of generality, we set $G=0$. Then we have
\be
W=Fh_1=rQ.
\ee
Note that this choice also sets the vorticity of $w$ to zero.

Finally, we have a single equation for $Q$ that in the tortoise coordinate
is of the form~\eqref{eq:schrotype} with
\be\label{eq:irrV}
V_{\text{irr}}=F\left[\frac{l(l+1)+3(F-1)}{r^2}-\kappa^2p_r\right].
\ee

\subsection{Semi-static case $W=0$}
Another possibility is to set $W=0$, while leaving $U$ generic. In this case~\eqref{cov_conserv}
relates $U$ and $Q$
\be
U=-\frac{irp'_t}{\omega\sigma}Q
\ee
and equation~\eqref{eq:eqQ}
becomes
\be\label{eq:eqQ0}
Q''+\frac{F' Q'}{F}+\left(\frac{\omega ^2}{F^2}-\frac{3}{r^2}+\frac{3-l^2-l+r^2 \kappa ^2 p_r+2 r^2 \kappa ^2
   \sigma}{r^2 F}\right) Q=0.
\ee
Then, using the tortoise coordinate, the last equation is of the Schr\"odinger type~\eqref{eq:schrotype} with
\be\label{eq:sstaticpot}
V_{\mathrm{s}}=F\left[\frac{l(l+1)+3(F-1)}{r^2}-\kappa^2\left(p_r+2\sigma\right)\right].
\ee

\subsection{Static case $U=W=0$}
Finally, we mention that if we fix both the fluid velocity perturbations to zero, then equation~\eqref{cov_conserv} turns into
\be
p'_tQ=0,
\ee
which is solved either by $Q=0$ or $p_t=\text{const}$. However, the latter possibility is not compatible with the background equations for our class of regular black holes. Therefore, this case is trivial since it gives $Q=0$, hence no perturbations.

\sect{Quasi-normal modes}
\label{sect:QNM}

We consider the irrotational potential~\eqref{eq:irrV}. In the following we restrict our analysis to it, having checked that the semi-static potential~\eqref{eq:sstaticpot} gives qualitatively similar results. Using the background equations~\eqref{eq:backgroundeq} we write $p_r$ in terms of $F$ and obtain
\be
\label{eq:pirr}
V_{\mathrm{irr}}(yR_s)=\frac{\mathcal{F}(y)}{R_s^2}\left[\frac{l(l+1)}{y^2}-\frac{3y^a}{(y^a+\alpha^a )^{\frac{3}{a}+1}}\right]\equiv\frac{v(y)}{R_s^2},
\ee
where we have introduced the dimensionless potential $v$ to factor out the dependence on $R_s$.

We derive the frequencies of the QNM using the WKB approximation up to third order~\cite{Iyer:1986np,Iyer:1986nq}. The potential~\eqref{eq:pirr} approaches zero both at the outer event horizon and in the $r_*\to \infty$ asymptotic region. Moreover, in the region outside the outer event horizon it is single-peaked, with a maximum $v_m$ at $y=y_m$. Depending on the value of $\alpha$, the potential may have other extrema inside the outer horizon. Their presence is irrelevant for the computation of the QNM spectrum, since only the exterior region matters.

The WKB method gives a good approximation when $\omega^2$ is close to the maximum $v_m$ of the potential. This is the case for modes with $l\gg n$, and in this limit the method is expected to reproduce the light-ring relation discussed for the general class of regular BHs with dS core in~\cite{Cadoni:2022chn}. For small $l$ the accuracy is not guaranteed a priori. However, for the Schwarzschild BH it is known that the third-order WKB frequencies are in excellent agreement with those obtained with the Leaver method~\cite{Leaver:1985ax,Konoplya:2003ii}, even for the fundamental mode with $l=2$. In that case the relative differences are of order $0.1\%$ for the real part and $0.2\%$ for the imaginary part, and they remain below $0.4\%$ also for $n=1$. Since the BHs considered here are smooth deformations of the Schwarzschild one  we expect the third-order WKB approximation to be similarly accurate  and we use it also for $n=0$ and $l=2$. Indeed, comparing the WKB results of Appendix~\ref{app:B} with those of \cite{Lutfuoglu:2026rqe, Bolokhov:2025egl}, we find relative differences ranging from very small values up to a maximum of $1.6\%$, reached for $(n,l)=(1,2)$ in the $a=3$ case. For all the other cases we compared, the differences remain below $0.8\%$, the largest ones being typically found in the real part of the frequencies.

In terms of the dimensionless quantities the WKB method gives the relation
\be
\label{eq:qnms}
\frac{i(\tilde{\omega}_n^2-v_m)}{\sqrt{-2v''_m\mathcal{F}_m^2}}-\Lambda_2-\Lambda_3=\beta,
\ee
where $\tilde{\omega}_n\equiv R_s\omega_n$, $\beta\equiv n+\frac{1}{2}$ and
\begin{equation}\label{eq:Lambda2}
\Lambda_2 = \frac{i}{32\mathcal{F}_m\sqrt{-2v_m''}}\left[(1+4\beta^2)\,\mathcal{A}_4
 -\frac{(7+60\beta^2)\mathcal{A}_3^{\,2}}{9}\right],
\end{equation}
\begin{equation}\label{eq:Lambda3}
\begin{split}
\Lambda_3 = -\frac{\beta}{2\,\mathcal{F}_m^{2}\,v_m''}\Biggl[\;
 &\frac{5\,(77+188\beta^2)}{6912}\,\mathcal{A}_3^{\,4}
 -\frac{51+100\beta^2}{384}\,\mathcal{A}_3^{\,2}\mathcal{A}_4
 +\frac{67+68\beta^2}{2304}\,\mathcal{A}_4^{\,2} \\
 &+\frac{19+28\beta^2}{288}\,\mathcal{A}_3\mathcal{A}_5
 -\frac{5+4\beta^2}{288}\,\mathcal{A}_6\Biggr].
\end{split}
\end{equation}
Here $\mathcal{A}_k=\left(\frac{\dd^2v}{\dd y_*^2}\right)^{-1}\frac{\dd^kv}{\dd y_*^k}\Big|_{y_*=y_{*m}}$, with $y_*=r_*/R_s$, written in the coordinate $y$, which read

\begin{align}
\mathcal{A}_3 &= 3\mathcal{F}_m' + \mathcal{F}_m\,\dfrac{v_m^{(3)}}{v_m''},\\
\mathcal{A}_4 &= 7\mathcal{F}_m'^{2}+4\mathcal{F}_m\mathcal{F}_m''+6\mathcal{F}_m\mathcal{F}_m'\,\dfrac{v_m^{(3)}}{v_m''}+\mathcal{F}_m^{2}\,\dfrac{v_m^{(4)}}{v_m''},\\
\mathcal{A}_5 &= 15\mathcal{F}_m'^{3}+30\mathcal{F}_m\mathcal{F}_m'\mathcal{F}_m''+5\mathcal{F}_m^{2}\mathcal{F}_m^{(3)} \nonumber\\
 &\quad +\bigl(25\mathcal{F}_m\mathcal{F}_m'^{2}+10\mathcal{F}_m^{2}\mathcal{F}_m''\bigr)\dfrac{v_m^{(3)}}{v_m''}
  +10\mathcal{F}_m^{2}\mathcal{F}_m'\,\dfrac{v_m^{(4)}}{v_m''}+\mathcal{F}_m^{3}\,\dfrac{v_m^{(5)}}{v_m''},\\
\mathcal{A}_6 &= 31(\mathcal{F}_m')^{4}+146\mathcal{F}_m\mathcal{F}_m'^{2}\mathcal{F}_m''+34\mathcal{F}_m^{2}\mathcal{F}_m''^{2}
  +57\mathcal{F}_m^{2}\mathcal{F}_m'\mathcal{F}_m^{(3)}+6\mathcal{F}_m^{3}\mathcal{F}_m^{(4)} \nonumber\\
 &\quad +\bigl(90\mathcal{F}_m\mathcal{F}_m'^{3}+120\mathcal{F}_m^{2}\mathcal{F}_m'\mathcal{F}_m''+15\mathcal{F}_m^{3}\mathcal{F}_m^{(3)}\bigr)\dfrac{v_m^{(3)}}{v_m''} \nonumber\\
 &\quad +\bigl(65\mathcal{F}_m^{2}\mathcal{F}_m'^{2}+20\mathcal{F}_m^{3}\mathcal{F}_m''\bigr)\dfrac{v_m^{(4)}}{v_m''}
  +15\mathcal{F}_m^{3}\mathcal{F}_m'\,\dfrac{v_m^{(5)}}{v_m''}+\mathcal{F}_m^{4}\,\dfrac{v_m^{(6)}}{v_m''},
\end{align}
and the subscript ``$m$'' means that the function is evaluated at the maximum of the potential $y_m$.
Equation~\eqref{eq:qnms} is a quite involved expression, which gives implicitly the real and imaginary parts of the QNM frequency $\omega$ as a function of $R_s$ and $\alpha$.
However, the metric function $\mathcal{F}$ and the potential $v$, hence $v_m$, $v^{(k)}_m$ and $\mathcal{F}_m$, do not depend explicitly on $R_s$, since they are functions of $y$ and $\alpha$ only. This is simply a consequence of the choice of dimensionless variables. Therefore, we can derive $\tilde{\omega}_n$ and study its behavior as a function of $\alpha$, which parametrizes the deviations from the frequencies of the Schwarzschild case.

\begin{figure}
    \centering
    \includegraphics[width=1\linewidth]{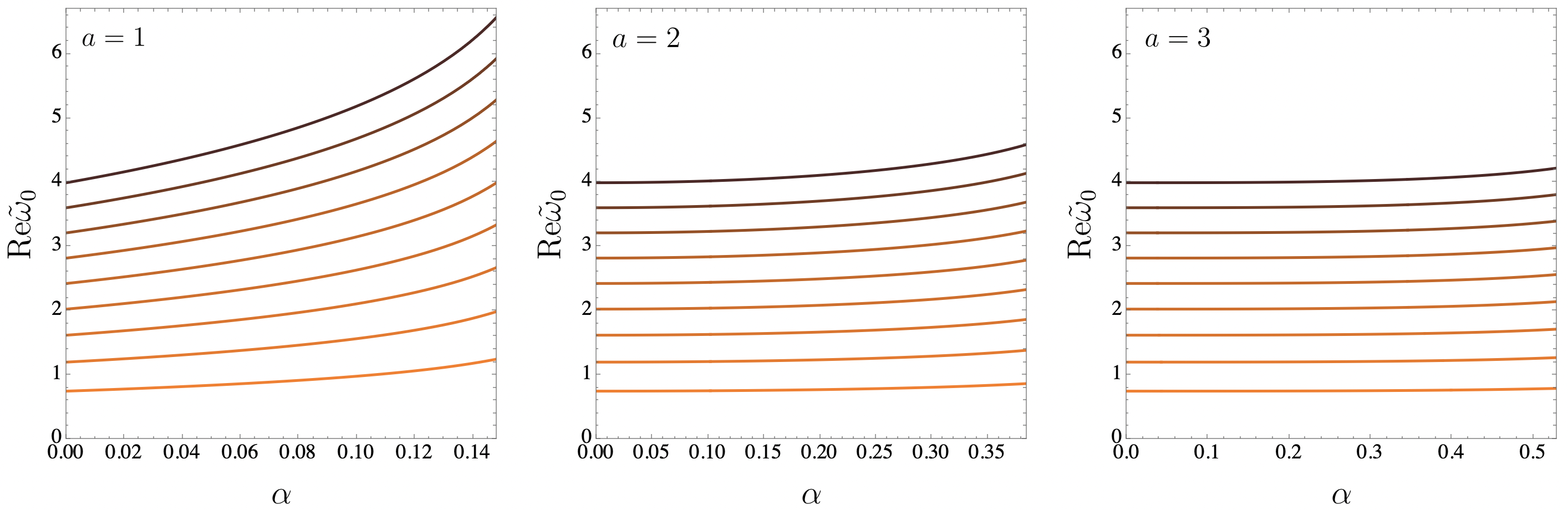}
    \caption{The plot of $\mathrm{Re}\,\tilde{\omega}_0$ as function of $\alpha\in[0,\alpha_e]$ for $l$ between 2 (orange) and 10 (black) and  $a=1,2,3$ }
    \label{fig:Re123}
\end{figure}
 
In order to derive $y_m$ analytically, we expand it in powers of $\alpha^a$ as
\be\label{eq:yexp}
y_m=y_{s}+\sum_{k=1}^{\infty}y_k\alpha^{ak},
\ee
where $y_{s}$ is the position of the maximum for the Schwarzschild BH, which reads
\be
y_{s}=\frac{9+3 L+\sqrt{81-42 L+9 L^2}}{4 L}, \qquad L\equiv l(l+1).
\ee
This is a reasonable approximation not only for small values of $\alpha$ but also for the full parameter region $\alpha\in\left[0,\alpha_e\right]$ describing BHs below extremality. Indeed, in the region outside the external horizon we have, by~\eqref{eq:yex} and~\eqref{eq:alphae},
\be
y\geq y_{h}\geq y_{he}=2^{\frac{1}{a}}\alpha_e\geq 2^{\frac{1}{a}}\alpha ,
\ee
so that $(\alpha/y)^a$ never exceeds $1/2$. Then we insert~\eqref{eq:yexp} into 
\be
v'(y_m)=0
\ee
and perturbatively solve for the coefficients $y_k$. It is convenient to write the higher-order corrections in terms of $y_s$ instead of $L$. We report here only the first correction, which is
\be
y_1=-\frac{y_s^{1-a}}{2 a}\frac{36+3 a (6+a)-\left[48+a (29+5 a)\right] y_s+2 (3+a)^2 y_s^2}{6+y_s \left(3 y_s-8\right)}.
\ee
However, we have derived the coefficients of the expansion~\eqref{eq:yexp} up to $k=10$, since close to extremality the expansion  converges slowly.

\begin{figure}
    \centering
    \includegraphics[width=1\linewidth]{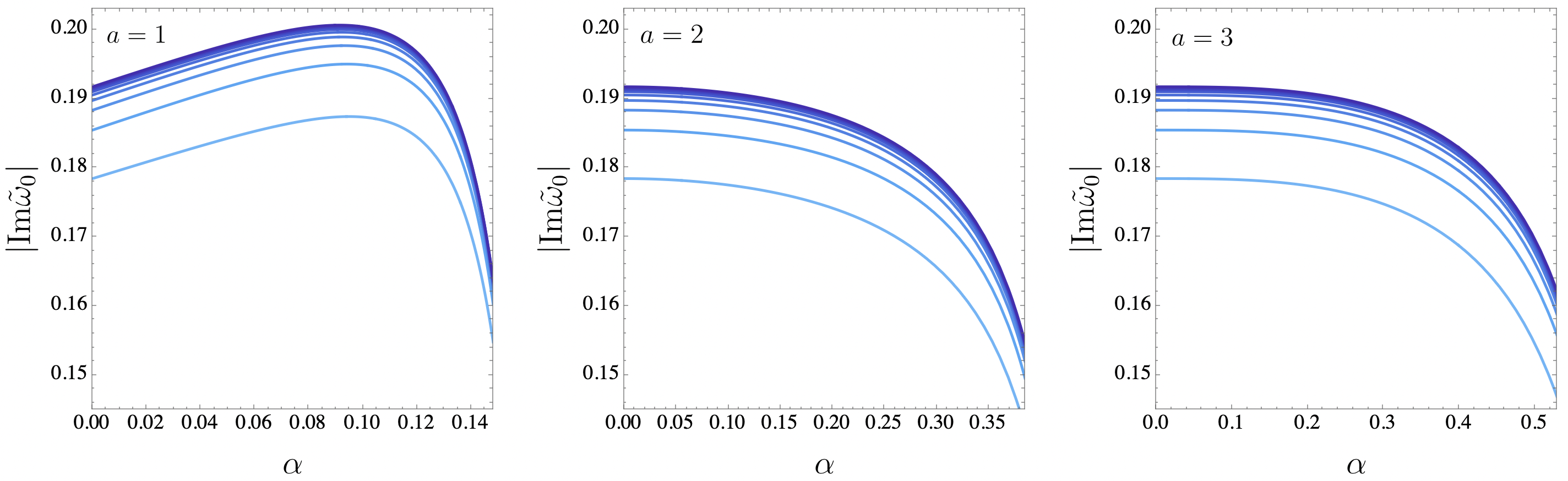}
    \caption{The plot of $|\mathrm{Im}\,\tilde{\omega}_0|$ as a function of $\alpha\in[0,\alpha_e]$ for $l$ between 2 (light blue) and 10 (dark blue) and $a=1,2,3$.}
    \label{fig:Im123}
\end{figure}

Once we have a perturbative expression for $y_m$ we can proceed to solve~\eqref{eq:qnms} to determine the real and imaginary parts of the QNM frequencies. For concreteness, in the following we choose $n=0$ and comment on other values when necessary. We show $\mathrm{Re}\,\tilde{\omega}_0$ and $\mathrm{Im}\,\tilde{\omega}_0$ as functions of $\alpha$ for $a=1,2,3$, obtained from~\eqref{eq:qnms} using the analytic expression for $y_m$ expanded up to $\mathcal{O}(\alpha^{10a})$. 
We first note that the imaginary part of the frequency is negative for all the values of $\alpha$ and $a$ that we have explored, in agreement with the linear stability of our solutions under axial perturbations.

From~\cref{fig:Re123} we see that as $\alpha$ increases towards extremality the real part increases ($a=1$) or stays roughly constant with a slight increase ($a=2,3$). However, the imaginary part has a different behavior. In fact, \cref{fig:Im123} shows that for $a=1$ the damping rate $|\mathrm{Im}\,\tilde{\omega}_0|$ grows up to a maximum and then decreases, while it decreases monotonically for $a=2,3$. Moreover, the real part increases with $l$, while the imaginary part becomes independent of $l$. 

This behavior can be checked analytically by expanding the frequencies for large $L$. Indeed, we find
\be
\mathrm{Re}\,\tilde{\omega}_n=\frac{2 \sqrt{L}}{3
   \sqrt{3}}\left[1+\frac{2^a\alpha ^a}{3^{a-1}a}+\mathcal{O}(\alpha^{2a})\right]+\mathcal{O}(1/\sqrt{L}),
\ee
\be\label{eq:ImwlargeL}
\mathrm{Im}\,\tilde{\omega}_n=-\frac{1+2n}{3\sqrt{3}}\left[1-\frac{2^{a-1}}{3^aa}(a^2+3a-6)\alpha^a+\mathcal{O}(\alpha^{2a})\right]+\mathcal{O}(1/L).
\ee
As expected, the real part grows with $\sqrt{L}$, while the imaginary part becomes independent of $L$.

\begin{figure}
    \centering
\includegraphics[width=0.9\linewidth]{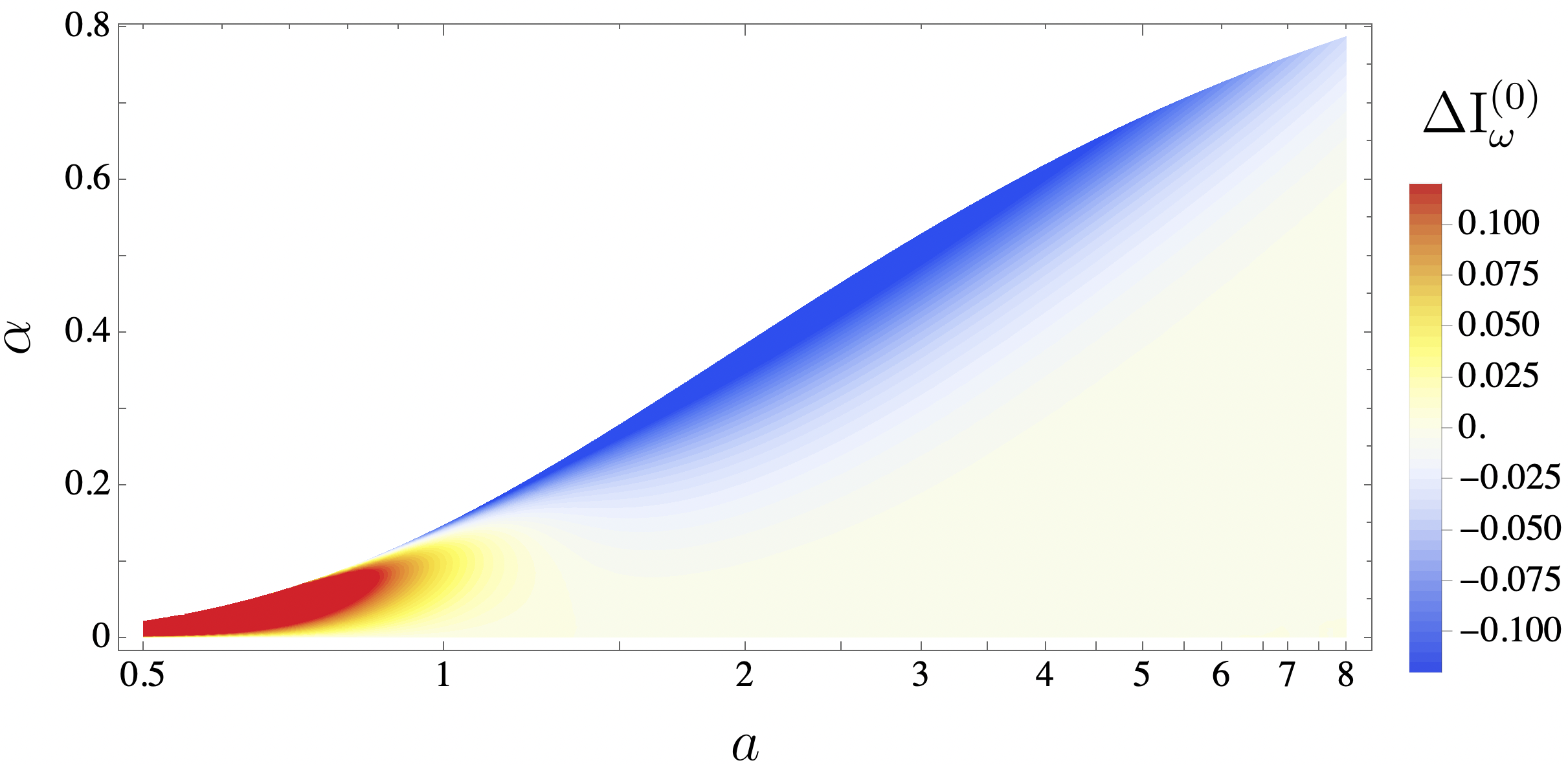}
    \caption{Region plot of $\Delta \mathrm{I}_{\omega}^{(0)}$ in the plane $(a,\alpha)$ for $a\in[1/2,8]$ and $\alpha\in [0,(4/27)^{1/a}]$ with $l=2$. The colors represent the values of the function, with the shades of blue and red representing negative and positive values, respectively.}
    \label{fig:DeltaI}
\end{figure}

In order to make the comparison with the Schwarzschild case easier, we define the following quantities
\be
\Delta\mathrm{R}_{\omega}^{(n)}\equiv\frac{\mathrm{Re} \, \omega_n}{\mathrm{Re} \, \omega_{s,n}}-1, \qquad \Delta\mathrm{I}_{\omega}^{(n)}\equiv\frac{\mathrm{Im} \, \omega_n}{\mathrm{Im} \, \omega_{s,n}}-1,
\ee
where $\omega_{s,n}$ are the QNM frequencies in the case of the Schwarzschild BH. These functions allow us to determine the threshold value of $a$ at which the maximum of $|\mathrm{Im}\,\tilde{\omega}_0|$ disappears and the function becomes monotonically decreasing (see~\cref{fig:Im123}). To this end, in~\cref{fig:DeltaI} we show a region plot of $\Delta\mathrm{I}_{\omega}^{(0)}$ in the plane $(a,\alpha)$, where the color grading represents positive (red shades) and negative (blue shades) values of $\Delta\mathrm{I}_{\omega}^{(0)}$, i.e. how much the imaginary parts of the frequencies deviate from those of the Schwarzschild BH.

We can easily see from the plots that there exists a threshold value $a_t< 2$ such that for $a<a_t$ the function $\Delta\mathrm{I}_{\omega}^{(0)}$ behaves like in the first panel of~\cref{fig:Im123}. It first grows until it reaches a maximum and then decreases. Conversely, for $a\ge a_t$ we have the behavior depicted in the second and third panels of~\cref{fig:Im123}, where $\Delta\mathrm{I}_{\omega}^{(0)}$ decreases monotonically with $\alpha$.

The value of $a_t$ depends on $l$ and $n$, and its functional dependence cannot be determined analytically because it requires to invert a complicated relation. Nevertheless, we can find a limit value $\bar{a}_t$ for large $l$. In fact, for any $n$, $a_t$ has a horizontal asymptote for large values of $l$. Then, depending on $n$, $a_t$ approaches $\bar{a}_t$ either from above ($n=0,1$) or from below ($n\geq 2$). However, this behavior appears to be highly dependent on the WKB order of approximation. What does not depend on it is the value of $\bar{a}_t$, because the WKB corrections $\Lambda_{2,3}$ go to zero for large $l$, and the same is expected for the higher-order corrections. Moreover, since we are interested in finding the value of $a$ for which $\Delta \mathrm{I}_{\omega}^{(n)}$ changes sign, it is sufficient to look at small $\alpha$. Therefore, we can use formula~\eqref{eq:ImwlargeL} and require that the coefficient of $\alpha^a$ in the square brackets vanish, which gives
\be
a^2+3a-6=0 \qquad \Rightarrow \qquad \bar{a}_{t}=\frac{1}{2}\left(\sqrt{33}-3\right)\simeq 1.372.
\ee
Hence we have
\be
a_t\xrightarrow[l\rightarrow \infty]{} \bar{a}_{t}, \qquad \forall n\geq 0.
\ee

\begin{figure}
    \centering
\includegraphics[width=0.9\linewidth]{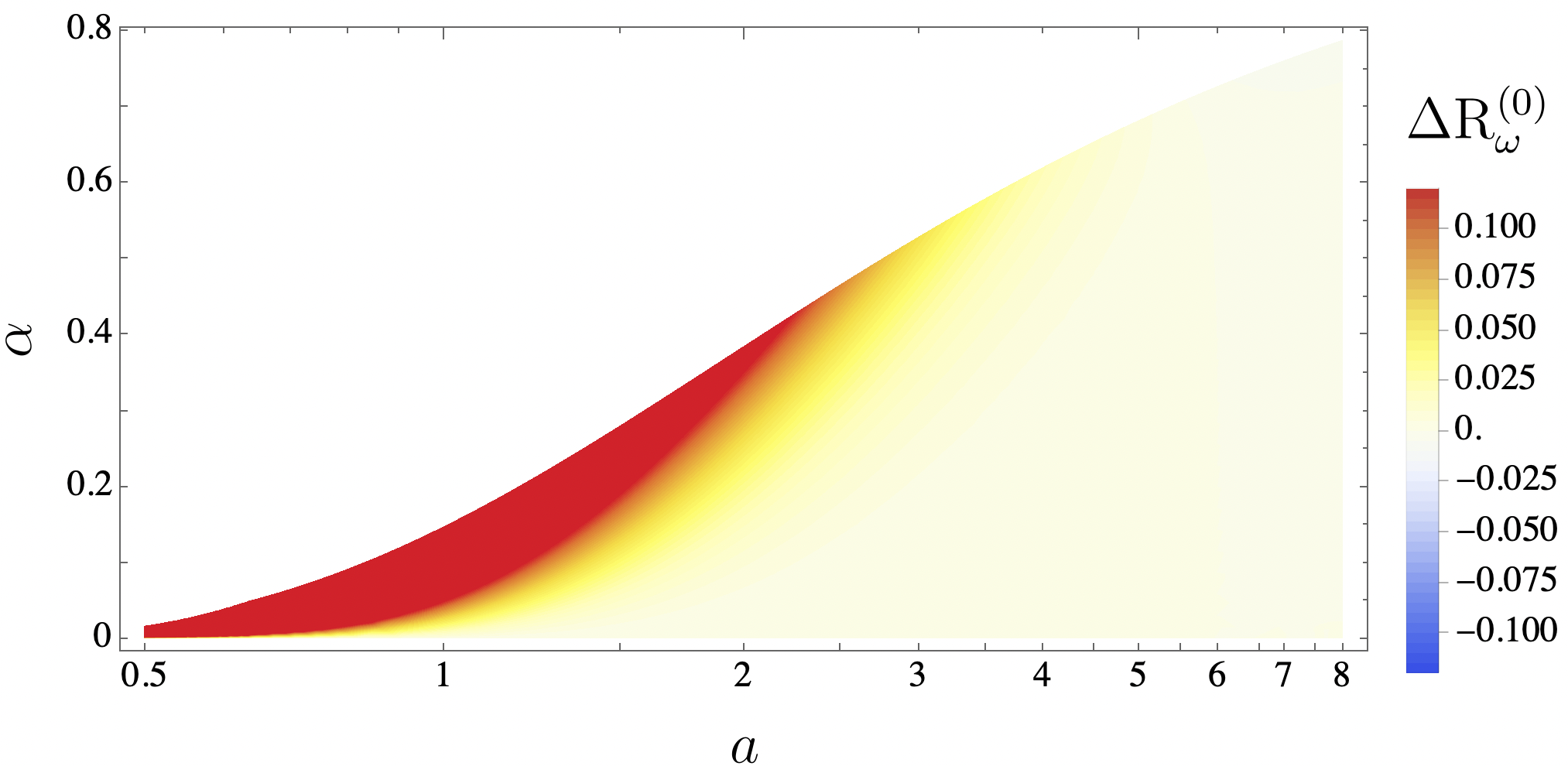}
    \caption{Region plot of $\Delta \mathrm{R}_{\omega}^{(0)}$ in the plane $(a,\alpha)$ for $a\in[1/2,8]$ and $\alpha\in [0,(4/27)^{1/a}]$ with $l=2$. The colors represent the values of the function, with the shades of blue and red representing negative and positive values, respectively.}
    \label{fig:DeltaR}
\end{figure}

For larger values of $a$ the imaginary part is closer to that of the Schwarzschild BH, and $|\Delta\mathrm{I}_{\omega}^{(0)}|$ tends to zero. This is expected since for $y\ge y_h$, which implies $y>\alpha$ as discussed above,
\be
\lim_{a\rightarrow +\infty}\mathcal{F}(y)=1-\frac{1}{y}.
\ee

We have also studied other values of $l$ and found that the case $l=2$ is a good representative of the qualitative behavior, which does not change much for higher $l$.

For completeness, in~\cref{fig:DeltaR} we depict $\Delta\mathrm{R}_{\omega}^{(0)}$, which is increasing in $\alpha$ and tends to zero for large values of $a$ as well.

Finally, in Appendix~\ref{app:B} we give some numerical values of the real and imaginary parts of the frequency for selected values of the parameters $a$ and $\alpha$, for $n=0,1$ and $l=2,3,4,5$.
These numerical values confirm the behavior of the QNM frequencies described above. Moreover, they may be useful as a reference for future investigations beyond the WKB approximation.

\subsection{QNMs in the extremal limit}
\label{sect:extremal}

 Now we discuss the behavior of the QNM spectrum when the regular BHs become extremal. They are characterized by nonvanishing values of both the real and imaginary parts of $\tilde{\omega}$. In particular, for $a\ge a_t$ the deviation of $\mathrm{Im}\,\tilde{\omega}$ from the Schwarzschild value is maximal at extremality (see~\cref{fig:DeltaI}). 

It is convenient to introduce the dimensionless Hawking temperature
\begin{equation}
    \mathcal{T}_H(\alpha) 
    \equiv 4\pi R_sT_H=\dfrac{(y_h^a-2\alpha^a)}{y_h(y_h^a+\alpha^a)}. \label{eq:hawkingTemp}
\end{equation}
It is easy to show (see below) that near extremality
\be
\label{nearex}
\mathrm{Re}\, \tilde{\omega}_n=b_n+ c_n \mathcal{T}_H^2+\mathcal{O}(\mathcal{T}_H^3),\quad\quad 
\mathrm{Im}\, \tilde{\omega}_n=d_n+ e_n \mathcal{T}_H^2+\mathcal{O}(\mathcal{T}_H^3),
\ee
where $b_n,c_n,d_n,e_n$ are dimensionless constants that depend on $n$, $l$ and $a$.
This is in agreement with what was shown in~\cite{Cadoni:2022chn} in the eikonal limit.
  
In order to derive explicitly the expansions~\eqref{nearex}, we exchange $\alpha$ for $\mathcal{T}_H$ and write the QNM frequencies as functions of $\mathcal{T}_H$. In general we cannot obtain $\alpha(\mathcal{T}_H)$ analytically. However, this can be done for the near-extremal limit. In fact, since $\mathcal{T}_H$ vanishes for $\alpha=\alpha_e$, it can be expanded near extremality in the small parameter $\varepsilon\equiv\alpha_e^{a}-\alpha^a$ without generating  a constant term. Once we have $\mathcal{T}_H(\varepsilon)$ we can invert the series to find $\varepsilon(\mathcal{T}_H)$. Since the frequencies depend analytically on $\alpha^a$, and hence on $\varepsilon$, this allows us to write $\tilde{\omega}_n(\mathcal{T}_H)$ for small $\mathcal{T}_H$, i.e. near extremality. Proceeding in this way we obtain
\be
\mathcal{T}_H(\varepsilon)=\frac{3^{\frac{3+a}{a}}\sqrt{\varepsilon}}{8^{\frac{1}{a}}}\left[1-\frac{(9+a) \sqrt{\varepsilon }}{2 a}+\frac{\left(81+63 a+5 a^2\right) \varepsilon }{8 a^2}-\frac{\left(243+486
   a+243 a^2+16 a^3\right) \varepsilon ^{3/2}}{16 a^3}\right]+\mathcal{O}(\varepsilon^{5/2}),
\ee
which, once inverted, finally gives
\be
\varepsilon(\mathcal{T}_H)=\frac{8^{\frac{2}{a}} \mathcal{T}_H^2}{9^{\frac{3+a}{a}}}\left[1+\left(\frac{2}{3}\right)^{\frac{3}{a}}\frac{9+a}{3a}\mathcal{T}_H+\left(\frac{2}{3}\right)^{\frac{6}{a}}\frac{3(12+a)}{4a^2}\mathcal{T}_H^2\right]+\mathcal{O}(\mathcal{T}_H^5).
\ee
The general expressions of the coefficients in~\eqref{nearex} are rather cumbersome, since $y_m$ is itself determined through a series expansion, and we do not report them here. We only give their numerical values for $n=0$ and $l=2$ in the cases $a=1,2,3$, obtained at third WKB order,
\be
\tilde{\omega}_0=1.25-0.16i-\mathcal{T}_H^2\left(0.09+0.02i\right)+\mathcal{O}(\mathcal{T}_H^3), \qquad \mathrm{for} \ a=1,
\ee
\be
\tilde{\omega}_0=0.86-0.14i-\mathcal{T}_H^2\left(0.04+0.02i\right)+\mathcal{O}(\mathcal{T}_H^3), \qquad \mathrm{for} \ a=2,
\ee
\be
\tilde{\omega}_0=0.79-0.15i-\mathcal{T}_H^2\left(0.02+0.02i\right)+\mathcal{O}(\mathcal{T}_H^3), \qquad \mathrm{for} \ a=3.
\ee

To summarize, near-extremal BHs have finite and nonvanishing QNM frequencies, and approach the extremal value smoothly, with corrections that are quadratic in the Hawking temperature. This is the same quadratic scaling found for the mass in~\eqref{scalingm}, so that the shift of the frequencies with respect to their extremal values is linear in the difference $M-M_e$ between the mass and its extremal value. For $l=2$ and $n=0$, at extremality the deviations from the Schwarzschild frequencies are of about $+67\%$, $+16\%$ and $+6\%$ for the real part, and $-12\%$, $-20\%$ and $-18\%$ for the imaginary part, for $a=1,2,3$ respectively. These are the largest deviations in our parameter space, which makes extremal BHs the most promising candidates for a signature in the ringdown signal. We stress that we have only considered the near-extremal regime. The near-horizon limit of the extremal geometry, which does not commute with the near-extremal one, is not addressed here. It is known that in the eikonal approximation in near-horizon, near-extremal limit $\mathrm{Im}\,\tilde{\omega}$ scales linearly with the temperature~\cite{Cadoni:2022chn}, implying a vanishing of $\mathrm{Im}\,\tilde{\omega}$ at extremality.
A detailed investigation of this regime is left for a future work.

\sect{Conclusions}
\label{sect:conclusions}
In this paper we have computed the QNM spectrum of axial gravitational perturbations for a broad class of regular BHs with a dS core, which contains the Fan--Wang, Bardeen and Hayward BHs as particular cases. Since the geometry is sourced by an anisotropic fluid, the perturbation equations must be closed with an additional condition on the fluid. We have considered an irrotational and a semi-static closure, which give qualitatively similar spectra, and we have reported the frequencies for the irrotational case in the WKB approximation up to third order. By dimensional analysis, $R_s\omega$ depends only on $a$ and on the ratio $\alpha=\ell/R_s$ and it is therefore the most natural parametrization to study the deviation from the Schwarzschild frequencies. The real part of the frequencies increases with $\alpha$, while the damping rate behaves differently depending on whether $a$ is above or below a threshold value $a_t$. For $a\ge a_t$ it decreases monotonically with $\alpha$, while for $a<a_t$ it first reaches a maximum and then decreases. In the large-$l$ limit the threshold is universal and given by $\bar{a}_t=(\sqrt{33}-3)/2\simeq1.37$, which we derived analytically. Close to extremality, the frequencies  differ from the extremal values by terms quadratic in the Hawking temperature. For $a\ge a_t$ the deviation of the damping rate from the Schwarzschild value is maximal at extremality, while for some $a<a_t$ it is maximal at a intermediate value of $\alpha$ below extremality. This behavior of the QNM spectrum has important implications at phenomenological level. It tells us that regular BHs with $a>a_t$, like the Hayward or the Bardeen ones, will have the strongest deviation from Schwarzschild in the GW signal when they are extremal. Conversely, BHs with $a<a_t$, like the Fan--Wang BH, will have a pronounced deviation from Schwarzschild at intermediate, non-extremal values of $\alpha$. These features, together with signatures coming from other observation channels, could be very useful both to determine the true nature of BHs and, eventually, to discriminate between different regular BH models. In particular, the deviations from the Schwarzschild frequencies at extremality reach tens of percent for $l=2$ and $n=0$, as shown in~\cref{sect:extremal}. A measurement of the fundamental mode and of its first overtone with the next-generation GW detectors could be used to constrain $\alpha$ and to discriminate between different values of $a$. Such a signature will be observable only if the hair $\ell$ is super-Planckian, so that $\alpha$ is not negligible. In this case the ringdown provides information complementary to that from BH imaging and from the orbits of stars around supermassive BHs~\cite{Cadoni:2022vsn}. 
The results of this paper confirm the peculiarity  of the Fan--Wang regular BH. This model not only has a strong signature for what concerns the orbits of the S2 star around Sgr~A$^*$~\cite{Cadoni:2022vsn}, but is also characterized by a non-monotonic behavior of the damping rate as a function of the additional BH hair $\alpha$. Additionally, the same model has the distinguishing feature of producing a minimal violation of the energy conditions (only the SEC is violated and only in the BH interior). 

A first natural important question is whether our results hold beyond the WKB approximation. For the Schwarzschild BH, the third-order WKB frequencies are known to agree very well with those obtained with the Leaver method provided $n\le l$, and we expect the same for our modified BHs. The numerical values in~\cref{app:B} can serve as a reference for such a comparison. For $a=1$ and $a=3$ the metric function is a rational function of $r$, which makes the continued-fraction approach potentially applicable, while for generic $a$ one could use time-domain integration or spectral methods. Moreover, the threshold $\bar{a}_t$ follows from the large-$l$ limit, where the WKB corrections vanish, hence it does not depend on them.

A second issue is isospectrality. For the Schwarzschild and Reissner--Nordstr\"om BHs the axial and polar perturbations are isospectral~\cite{Chandrasekhar:1975nkd, Chandrasekhar:1979iz}, but this property is not expected to hold in general. Our analysis is restricted to the axial sector, so it does not allow us to establish whether isospectrality holds for our class of BHs. Moreover, the axial spectrum itself depends on the closure chosen for the fluid, as shown by the different potentials~\eqref{eq:irrV} and~\eqref{eq:sstaticpot}, although the qualitative behavior is the same. 
The polar sector, which gives a set of coupled equations and requires more conditions on the fluid is left for future investigations. A possible breaking of isospectrality would provide an additional signature of these BHs. In this regards, see the recent work~\cite{Liu:2026dsu}. 

Finally, we comment on stability. For all the modes that we have computed, we found $\mathrm{Im}\,\omega<0$, which is consistent with the linear stability of the axial perturbations. However, a proof of stability would require a dedicated analysis beyond the WKB approximation. The thermodynamical stability of these BHs is controlled by the specific heat. As discussed in~\cref{sect:backgeometry}, $C_\ell$ is positive for BHs close to extremality and negative for those with small $\alpha$. Therefore, the BHs with the strongest ringdown signature are also locally stable from the thermodynamical point of view.

Our analysis has a few limitations. We considered static and spherically symmetric BHs, while astrophysical BHs are expected to rotate and the ringdown of a merger remnant is typically characterized by a sizable spin. The generalization to rotating regular BHs is necessary for a quantitative comparison with data, but it is not straightforward in the presence of an anisotropic fluid. The fluid is also an effective description of the physics that regularizes the singularity and the closure of the perturbation equations is not uniquely fixed by it. It would be interesting to relate the origin of the effective anisotropic fluid to the renormalizable and unitary theory of quantum gravity defined using purely virtual particles~\cite{Anselmi:2017yux, Anselmi:2018ibi, Anselmi:2018tmf, Piva:2023eaj}, whose presence can leave a remnant even at classical level~\cite{Anselmi:2018bra}.

We leave these issues, together with the polar sector discussed above, to future work.

\vskip.3 truecm \noindent {\large \textbf{Acknowledgments}}

\vskip .5 truecm

We are grateful to P. Pani and A. P. Sanna for useful comments. We acknowledge financial support by the INFN TEONGRAV specific initiative.

\appendix

\renewcommand{\thesection}{\Alph{section}} \renewcommand{\theequation}{%
\thesection.\arabic{equation}} \setcounter{section}{0}

\sect{Displacement vector}
\label{app:A}
In order to close the system we relate the perturbations $U$ and $W$ through a displacement vector $\xi^\alpha$ \cite{Mondal:2026hki,Rodriguez-Ruiz:2026xye} by imposing that the normalization conditions are preserved under a lagrangian perturbation
\be
\Delta(u_{\mu}u^{\mu})=0, \qquad \Delta(w_{\mu}w^{\mu})=0, \qquad \Delta(u_{\mu}w^{\mu})=0,
\ee
where
\be
\Delta=\delta+\mathcal{L}_{\xi}
\ee
and $\mathcal{L}_{\xi}$ is the Lie derivative along $\xi$. For axial perturbations we parametrize $\xi$ as

\be
\xi^{\alpha}=\left(0,0,0,-\frac{X(r,t)}{\sin\theta}\partial_{\theta}Y_{l0}\right).
\ee
Then we have
\be \label{UWX}
U=\frac{i\omega r^2X}{F}, \qquad W=r^2FX',
\ee
where $X(r)$ is the Fourier transform of $X(r,t)$. Equations~\eqref{eq:eqQ} and~\eqref{eq:eqTA} become

\be\label{eq:eqQ2}
Q''+\frac{F' Q'}{F}+\left(\frac{\omega ^2}{F^2}-\frac{3}{r^2}+\frac{3-l^2-l+r^2 \kappa ^2 p_r+2 r^2 \kappa ^2
   \sigma}{r^2 F}\right) Q-2r\kappa^2\sigma X'=0,
\ee

\be\label{eq:eqX}
X''+\left(\frac{2}{r}+\frac{F'}{F}-\frac{p_t'}{\sigma}\right) X'+\frac{\omega ^2
   X}{F^2}+\frac{p_t'Q}{r F \sigma}=0.
\ee
Finally, a further redefinition $(Q,X)\rightarrow (Z,Y)$
\be
Q=Z+DY, \qquad X=AY,
\ee

\be
D=\kappa^2\int^r_{r_0}\dd z\frac{\sqrt{\sigma(z)}}{z}, \qquad A=\frac{1}{r^2\sqrt{\sigma}}
\ee
brings the equation to the correct form in the tortoise variable, i.e.
\be
Z''+\frac{F'}{F}Z'+\frac{\omega^2-V_{ZZ}}{F^2}Z-\frac{V_{ZY}}{F^2}Y=0,
\ee
\be
Y''+\frac{F'}{F}Y'+\frac{\omega^2-V_{YY}}{F^2}Y-\frac{V_{YZ}}{F^2}Z=0,
\ee
with
\be
V_{ZZ}=-\dfrac{F}{r^2}[l(l+1)-3+3F-\kappa^2 r^2 p_r-2\kappa^2 r^2 \sigma+\frac{D^2 r^3p_t'}{\sqrt{\sigma}}],
\ee
\begin{align}
V_{ZY} =&\frac{F}{r^2}\Bigg\{D \bigg[ l(l+1) - 4 - 2\kappa^2 r^2 \left(p_r + \sigma\right)
      + \frac{r\, p_t'}{2\sigma} \left(1 + \kappa^2 r^2 p_r + 2 r^2 \sqrt{\sigma}\right) \bigg]- \kappa^2 \sqrt{\sigma} \left(1 + \kappa^2 r^2 p_r\right) \Bigg\}
      \nonumber\\
    &+ \frac{F^2}{r^2}\Bigg\{ D \bigg[ 4 + \frac{3 r\, p_t'}{2\sigma}
      + \frac{r^2 p_t'^{\,2}}{4\sigma^2}
      + \frac{r^2 p_t''}{2\sigma} \bigg]
      + \frac{\kappa^2 r \left(2 p_t' - \sigma'\right)}{2\sqrt{\sigma}} \Bigg\},
\end{align}
\be
V_{YZ}=-\dfrac{DrF p'_t}{  \sqrt{\sigma}},
\ee
\be
V_{YY}=\frac{-F}{2r\sigma}\left[r F p_t''+\frac{r F p_t'^2}{2 \sigma }+\left(1+3 F+r^2 \kappa ^2 p_r+2 r^2 \sqrt{\sigma}
   \right) p_t'-\frac{2 \left(1-F+r^2 \kappa ^2 p_r\right) \sigma }{r}\right].
\ee
Thus in this case the systems describes two independent, coupled perturbations. Note that an arbitrary constant remain unspecified in $D$. It should be fixed on a case by case basis by requiring the correct behavior for $V_{ij}$.

\sect{Numerical tables}
\label{app:B}

In this appendix we collect the QNM frequencies $\tilde\omega$ for the values of $a$, $n$, $l$ and $\alpha=x\,\alpha_e$ considered in the main text for various values of $x$. The frequencies are computed at third order in the WKB approximation. The position $y_m$ of the maximum of the potential, which enters the WKB formula~\eqref{eq:qnms}, is obtained analytically by expanding it in powers of $\alpha^{a}$ up to $\mathcal{O}(\alpha^{10a})$. The tables thus give the frequencies directly from the analytic expansion, without having to solve numerically for the maximum at each value of the parameters.

For the cases presented in this appendix, we have also computed the 6th order of WKB expansion and checked that it does not change sensibly the results.

\begin{table}[H]
\centering
\begin{tabular}{|cc|c|c|c|c|c|}
\hline
$n$ & $l$ & $0$ & $0.2\,\alpha_e$ & $0.5\,\alpha_e$ & $0.8\,\alpha_e$ & $1\,\alpha_e$ \\
\hline
0 & 2 & $0.7463 - 0.1784\,i$ & $0.7970 - 0.1820\,i$ & $0.8975 - 0.1865\,i$ & $1.0559 - 0.1854\,i$ & $1.2486 - 0.1571\,i$ \\
 & 3 & $1.1985 - 0.1855\,i$ & $1.2783 - 0.1893\,i$ & $1.4363 - 0.1941\,i$ & $1.6847 - 0.1927\,i$ & $1.9900 - 0.1630\,i$ \\
 & 4 & $1.6180 - 0.1880\,i$ & $1.7250 - 0.1922\,i$ & $1.9363 - 0.1969\,i$ & $2.2683 - 0.1952\,i$ & $2.6780 - 0.1650\,i$ \\
 & 5 & $2.0250 - 0.1900\,i$ & $2.1576 - 0.1935\,i$ & $2.4207 - 0.1982\,i$ & $2.8339 - 0.1963\,i$ & $3.3450 - 0.1660\,i$ \\
\hline
1 & 2 & $0.6920 - 0.5498\,i$ & $0.7466 - 0.5594\,i$ & $0.8551 - 0.5710\,i$ & $1.0248 - 0.5644\,i$ & $1.2062 - 0.4825\,i$ \\
 & 3 & $1.1647 - 0.5628\,i$ & $1.2470 - 0.5738\,i$ & $1.4098 - 0.5874\,i$ & $1.6650 - 0.5817\,i$ & $1.9620 - 0.4940\,i$ \\
 & 4 & $1.5930 - 0.5690\,i$ & $1.7017 - 0.5799\,i$ & $1.9166 - 0.5935\,i$ & $2.2537 - 0.5875\,i$ & $2.6560 - 0.4970\,i$ \\
 & 5 & $2.0040 - 0.5720\,i$ & $2.1389 - 0.5828\,i$ & $2.4049 - 0.5965\,i$ & $2.8223 - 0.5902\,i$ & $3.3270 - 0.4990\,i$ \\
\hline
\end{tabular}
\caption{QNM frequencies for $a=1$ and various values of $\alpha$. They are derived analytically using the WKB approximation to the third order and expanding $y_m$ up to $\mathcal{O}(\alpha^{10a})$.}
\label{tab:a1}
\end{table}

\begin{table}[H]
\centering
\begin{tabular}{|cc|c|c|c|c|c|}
\hline
$n$ & $l$ & $0$ & $0.2\,\alpha_e$ & $0.5\,\alpha_e$ & $0.8\,\alpha_e$ & $1\,\alpha_e$ \\
\hline
0 & 2 & $0.7463 - 0.1784\,i$ & $0.7496 - 0.1779\,i$ & $0.7679 - 0.1745\,i$ & $0.8100 - 0.1645\,i$ & $0.8641 - 0.1426\,i$ \\
 & 3 & $1.1985 - 0.1855\,i$ & $1.2035 - 0.1850\,i$ & $1.2320 - 0.1818\,i$ & $1.2972 - 0.1721\,i$ & $1.3832 - 0.1499\,i$ \\
 & 4 & $1.6180 - 0.1880\,i$ & $1.6248 - 0.1878\,i$ & $1.6625 - 0.1847\,i$ & $1.7491 - 0.1748\,i$ & $1.8640 - 0.1520\,i$ \\
 & 5 & $2.0250 - 0.1900\,i$ & $2.0327 - 0.1892\,i$ & $2.0794 - 0.1860\,i$ & $2.1868 - 0.1761\,i$ & $2.3300 - 0.1540\,i$ \\
\hline
1 & 2 & $0.6920 - 0.5498\,i$ & $0.6961 - 0.5480\,i$ & $0.7187 - 0.5368\,i$ & $0.7685 - 0.5035\,i$ & $0.8160 - 0.4359\,i$ \\
 & 3 & $1.1647 - 0.5628\,i$ & $1.1703 - 0.5612\,i$ & $1.2017 - 0.5513\,i$ & $1.2721 - 0.5204\,i$ & $1.3530 - 0.4530\,i$ \\
 & 4 & $1.5930 - 0.5690\,i$ & $1.6001 - 0.5672\,i$ & $1.6400 - 0.5573\,i$ & $1.7305 - 0.5267\,i$ & $1.8420 - 0.4590\,i$ \\
 & 5 & $2.0040 - 0.5720\,i$ & $2.0129 - 0.5701\,i$ & $2.0614 - 0.5603\,i$ & $2.1719 - 0.5297\,i$ & $2.3120 - 0.4620\,i$ \\
\hline
\end{tabular}
\caption{QNM frequencies for $a=2$ and various values of $\alpha$. They are derived analytically using the WKB approximation to the third order and expanding $y_m$ up to $\mathcal{O}(\alpha^{10a})$.}
\label{tab:a2}
\end{table}

\begin{table}[H]
\centering
\begin{tabular}{|cc|c|c|c|c|c|}
\hline
$n$ & $l$ & $0$ & $0.2\,\alpha_e$ & $0.5\,\alpha_e$ & $0.8\,\alpha_e$ & $1\,\alpha_e$ \\
\hline
0 & 2 & $0.7463 - 0.1784\,i$ & $0.7466 - 0.1783\,i$ & $0.7509 - 0.1760\,i$ & $0.7663 - 0.1664\,i$ & $0.7888 - 0.1469\,i$ \\
 & 3 & $1.1985 - 0.1855\,i$ & $1.1990 - 0.1853\,i$ & $1.2057 - 0.1832\,i$ & $1.2304 - 0.1745\,i$ & $1.2685 - 0.1559\,i$ \\
 & 4 & $1.6180 - 0.1880\,i$ & $1.6188 - 0.1882\,i$ & $1.6277 - 0.1861\,i$ & $1.6604 - 0.1774\,i$ & $1.7120 - 0.1590\,i$ \\
 & 5 & $2.0250 - 0.1900\,i$ & $2.0252 - 0.1896\,i$ & $2.0362 - 0.1875\,i$ & $2.0767 - 0.1789\,i$ & $2.1410 - 0.1600\,i$ \\
\hline
1 & 2 & $0.6920 - 0.5498\,i$ & $0.6924 - 0.5494\,i$ & $0.6977 - 0.5420\,i$ & $0.7144 - 0.5114\,i$ & $0.7239 - 0.4512\,i$ \\
 & 3 & $1.1647 - 0.5628\,i$ & $1.1652 - 0.5624\,i$ & $1.1730 - 0.5558\,i$ & $1.1998 - 0.5284\,i$ & $1.2311 - 0.4718\,i$ \\
 & 4 & $1.5930 - 0.5690\,i$ & $1.5936 - 0.5683\,i$ & $1.6033 - 0.5619\,i$ & $1.6379 - 0.5351\,i$ & $1.6840 - 0.4790\,i$ \\
 & 5 & $2.0040 - 0.5720\,i$ & $2.0051 - 0.5712\,i$ & $2.0167 - 0.5649\,i$ & $2.0587 - 0.5383\,i$ & $2.1190 - 0.4820\,i$ \\
\hline
\end{tabular}
\caption{QNM frequencies for $a=3$ and various values of $\alpha$. They are derived analytically using the WKB approximation to the third order and expanding $y_m$ up to $\mathcal{O}(\alpha^{10a})$.}
\label{tab:a3}
\end{table}

\bibliographystyle{JHEP} 
\bibliography{mybiblio}

\end{document}